# Bridging the Reality Gap: Automated Co-Evolution of Industrial Digital Twins Using Virtual Commissioning System Models

Jérôme Pfeiffer
*University of Stuttgart*
Stuttgart, Germany
jerome.pfeiffer@isw.uni-stuttgart.de

Sharon-Naemi Stiliadou
*University of Stuttgart*
Stuttgart, Germany
sharon-naemi.stiliadou@isw.uni-stuttgart.de

Andreas Wortmann
*University of Stuttgart*
Stuttgart, Germany
andreas.wortmann@isw.uni-stuttgart.de

Alexander Fay
*Ruhr University Bochum*
Bochum, Germany
alexander.fay@rub.de

***Abstract*—This paper presents a vision for addressing model-based engineering and continuous lifecycle maintenance of industrial digital twins (DTs). The core research question we tackle is how to automatically prevent DTs from becoming functionally obsolete when their physical twin and underlying engineering models inevitably evolve over time. Current engineering practices treat DTs as handcrafted software artifacts, failing to provide automated mechanisms that resolve inconsistencies in changing physical twin models and systematically propagate those updates to the DT architecture. We propose a novel, end-to-end model-based co-evolution strategy that leverages virtual commissioning system models (VCSMs) as the definitive, multi-domain baseline for aligning physical reality with the DT. By integrating software language engineering, model-driven software engineering, and AI-assisted modeling, our proposed approach automatically identifies structural and behavioral differences between VCSM versions, repairs introduced model inconsistencies, and dynamically generates the dependent software components of the DT architecture. This automation promises to eliminate the manual software engineering bottleneck in DT maintenance, ensuring continuous fidelity between the physical and digital twin to support reliable, long-term operational decision-making.**

***Index Terms*—virtual commissioning, digital twin, co-evolution**

## I. Introduction

Industry increasingly uses digital twins (DTs) [1], [2] to analyze, control, and predict the behavior of cyber-physical production systems (CPPSs) across various domains [3]. As DTs are complex, independent software systems [4], their architecture, such as their interfaces and database schemas, depends fundamentally on the physical twin (PT) they represent [2], [3]. Currently, DTs are handcrafted artifacts requiring software engineering expertise. While initial PT engineering models could be used to automate DT generation [5], PTs continuously evolve due to wear-and-tear, environmental shifts, or planned updates. This divergence makes early models and their corresponding DTs obsolete [6], thereby drastically reducing their usefulness and reliability over time. This creates two critical, error-prone co-evolution challenges: 1) *co-evolution of PT models and reality* to prevent poor operational decisions, and 2) *co-evolution of the DT architecture and PT models* to ensure continued software functionality. Addressing these challenges currently requires largely manual, individual updates to both systems, which is time-consuming and demands comprehensive domain expertise. To overcome this bottleneck, we propose an automated, end-to-end model-based engineering approach combining software language engineering, model-driven software engineering, and AI-assisted modeling. In this paper, we focus on virtual commissioning system models (VCSMs) [7] for CPPSs. As the most detailed, multi-domain representations of CPPSs, VCSMs provide an ideal baseline. By automatically detecting structural and behavioral discrepancies between VCSM versions, repairing model inconsistencies, and dynamically generating the dependent DT architectural components, our approach aims to ensure continuous, automated fidelity between physical and digital twins.

Partly funded by the Federal Ministry for Economic Affairs and Energy (BMWE) – growING – 13IPC036G. Website: https://www.growingdigitaltwin.de, and by the Innovation Campus Future Mobility – Website: https://www.icm-bw.de/en/.

## II. State of the Art and Its Limitations

To maintain synchronization between a PT and its DT, the underlying engineering models must be continuously updated. Virtual commissioning (VC) is essential for validating control logic and safety before physical modifications occur [8].

AutomationML (AML) [9] is a prominent standard for cross-disciplinary engineering data exchange between computer-aided design (CAD) tools, programmable logic controller (PLC) programming environments, HMI/SCADA, simulation tools, and more [10], unifying topology via CAEX [11], geometry via COLLADA [12], and behavior via PLCopen XML [13]. However, because these domain-specific models (DSMs) are traditionally developed in isolated silos [14], propagating changes (*e.g.,* introducing a new sensor) remains a largely manual process in industrial practice. This is highly error-prone, scaling poorly as the CPPS evolves [15].

### *A. Model Evolution*

In model-driven software engineering, models are central development artifacts used for system design, analysis, and runtime configuration [16]. These machine-processable models conform to software languages with abstract syntax, concrete syntax, and semantic mappings [17]. Transformations for analysis or code generation realize their semantics on abstract [18] or concrete syntax [19].

*a) Model Change Impact Analysis:* Change impact analysis (CIA) studies the effects of model modifications and detects intra- and inter-model inconsistencies [20]. Existing approaches trace changes using Unified Modeling Language (UML) graph relations [21], megamodels [22], or explicit linking models [23]. Consistency rules are commonly expressed in Object Constraint Language (OCL) [20], nested graph constraints [24], or related rule-based languages [25]. AI-based CIA approaches are emerging [26]. For example, large language models (LLMs) have been used to identify inconsistencies between SysML model versions [27], though repairs remain manual. Generative adversarial networks have also been explored for generating consistent models [28]. For AML, dependencies between DSM elements can be modeled through manually created identifiers linking AML elements [29], but without automated consistency checking. Another approach distinguishes static and dynamic constraints for consistency and repair generation [30], though it is limited to single CAEX models. A three-layer method specifies dependencies and consistency rules between AML elements [31], but requires manual setup and lacks automated repair algorithms.

*b) Model Change Propagation:* Automated change propagation (CP) supports rapid development cycles [32]. One approach combines triple graph grammars and graph transformation to merge changes from multiple developers [33], but requires the languages of the DSMs to be encoded as triple graph grammars and scales poorly for large changes. Bidirectional model transformations can preserve consistency across models [34], though they require complete language specifications. Loupe [35] tracks model changes across versions but does not automatically propagate or repair inconsistencies, while another method synchronizes model versions using view models as interchange formats [36] but requires manually created transformations.

*c) Model Repair:* Model repair restores consistency after model modifications. One approach recursively explores a model state tree to generate repair sequences for UML models [37], but requires manual selection of the final repair and is limited to UML with OCL constraints. Graph transformation techniques have also been used to propagate repairs based on consistency rules [24], although they cannot handle circular conflicts. LLM-based repair approaches are increasingly explored. RepairAgent [38] combines prompts, state-machine guidance, and repair tools for program repair, but has not been evaluated for heterogeneous VCSMs. Another approach [39] uses positive and negative test pairs to guide LLM-based repairs, though it still requires continuous user input and has not yet been validated for VCSMs. An experience report [40] highlights key limitations of current repair approaches: (1) tree-learning approaches require expertise in abstract syntax and OCL, (2) neural-network methods suffer from limited training data of defective and repaired models, and (3) automated planning is difficult because the desired repaired model is often unknown beforehand.

### *B. Digital Twins*

A DT is a software system that uses data, models, and services to monitor and optimize the behavior of the PT [41]. This is in line with many popular definitions of DTs, such as the 5D model [2] or the characterization of DTs based on data flows [1], and has been standardized in ISO 23247 and ISO 30173. In both standards, the DT is connected to the original system, analyzes its data, and supports or makes decisions.

*a) Model-Driven Software Engineering of Digital Twins:* There are various approaches for generating DTs from software models (*e.g.,* from UML models) [42]. These approaches assume a component-based reference software architecture of the DT [43]. AML4DT [44] provides a model-to-model transformation from AML to DTDL, a Microsoft Azure DT modeling language focusing on structural data descriptions. Another approach [45] uses Modelica mainly as a continuous-behavior simulation kernel inside DTs or as a target of automated model generation from other engineering artifacts. Recent mapping studies [46] show that Modelica and VC models only serve as standalone simulations for testing PLC logic or as the simulation core of a DT [47], but not to synthesize the DT software architecture according to ISO 23247. Recent work [48] highlights various steps and requirements that need to be fulfilled to lift VCSMs to the operational phase of the DT. However, methods to automate these steps are missing, and design cycles that return to the VCSM during operation are not considered.

> Critically, most current DT synthesis approaches generate the DT once from the engineering models. While individual approaches support consistency checking, repair, or synchronization for selected models, there is no integrated pipeline that analyzes and propagates changes across heterogeneous VCSMs and updates an existing DT accordingly. Consequently, physical modifications of the CPPS still require substantial manual effort to keep the PT models and the DT architecture aligned—a fundamental bottleneck for the scalable, long-term operation of DTs.

## III. Automated DT–PT Co-Evolution

Our overall goal is to devise a novel set of integrated methods to automatically update DTs based on changes to the VCSM of the PT. To this end, manual changes to the individual VCSMs must be propagated across the complete VCSM to ensure their consistency before generating the updated parts of the DTs from them. Achieving this requires our method to satisfy the following three core requirements:

- **Req-1: Automated Change Impact Analysis Across Heterogeneous Models.**
  *Justification:* Traditionally, DSMs are developed in isolated silos, meaning change propagation is largely manual, highly error-prone, and scales poorly as the CPPS evolves [14], [15]. Current attempts to manage dependencies in AML rely on manually created identifiers and lack automated consistency checking [29], or are limited to single models [30].
  *Specification:* The proposed method must capture VCSMs comprehensively at both the abstract model and concrete AML language levels. It requires configurable consistency checking utilizing AML syntax alongside dynamic fuzzing methods to compute behavioral differences. This enables a holistic CIA across all VCSM components to systematically identify structural and semantic inconsistencies.
- **Req-2: Highly Automated Model Repair and Validation.**
  *Justification:* Existing model repair strategies are hindered by the need for deep domain expertise [37] or the inability to handle complex, circular conflicts [24]. While emerging AI-based tools show promise, they still require continuous user input, struggle with defining the target repaired state, and have not been validated for heterogeneous VCSMs [39], [40].
  *Specification:* The method must support efficient, highly automated model repair through CP both within individual DSMs and across different VCSM versions. To minimize manual intervention, the approach must be capable of classifying proposed changes, suggesting transformations to resolve or prevent inconsistencies, and automatically applying and validating these changes against predefined simulation scenarios.
- **Req-3: Traceable and Incremental Digital Twin Derivation.**
  *Justification:* Current transformations from software models to DTs typically yield standalone simulation sets rather than fully operational DT software architectures compliant with ISO 23247 [44], [46], [47]. Furthermore, actionable methods to transition VCSMs into the operational DT phase are lacking [48]. Because generating or synchronizing models from scratch scales poorly for large changes [33], maintaining the DT must be continuous and targeted.
  *Specification:* The method must utilize a knowledge graph (KG) to explicitly link DT data requirements to specific VCSM elements, ensuring strict bidirectional traceability. Leveraging this traceability, the derivation process must be incremental—detecting specific structural or behavioral modifications to update only the affected components of the DT, thereby avoiding resource-intensive complete system rebuilds during the operational lifecycle.

The following subsections describe the integrated methods that realize VCSM and DT co-evolution (*cf.* Fig. 1).

## *A. Augmented Multi-Level Knowledge Graph Representation*

To leverage advanced reasoning mechanisms, such as rule-based reasoning, structured querying, and description logic for CIA and CP, we propose a systematic approach to translate AML VCSMs, such as CAD, state machines, kinematics, dynamics, and I/O models, which collectively emulate the behavior of a CPPS, into an augmented, multi-level KG. Unlike prior approaches that solely focus on translating model-level information and often omit parts of the AML standard, our approach captures both model-level (instance) data and language-level properties (abstract and concrete syntax). Furthermore, it integrates auxiliary links to broader system usage contexts, such as requirements, documentation, and testing artifacts.

To systematically determine the necessity of CP and CIA for a modified AML VCSM (V2) compared to its predecessor (V1), our methodology first checks whether V2 is consistent and executable. Technical consistency issues, such as broken cross-model references or a failing compilation, are resolved via CIA and CP (*cf.* Sec. III-B–III-D) before any behavior is compared. For executable versions, we then distinguish identical simulation behavior (safe refactoring), intended behavioral changes, and unintended divergences. To separate these cases, for which explicit test oracles are frequently absent, we employ a novel automated framework for the systematic differential fuzzing [49], [50] of VCSMs. While traditional fuzzing [51], [52] typically seeks crash-inducing inputs, our automated differential approach [53], [54] stimulates both VCSM versions with identical, systematically selected simulation scenarios and configuration parameters to record and compare their outputs. By applying and evaluating various fuzzing strategies, this framework isolates behavioral discrepancies to help developers assess whether the changes are valid or require CP and further repair.

*Behavioral equivalence criteria.* Both versions are simulated with identical initial states, inputs, and parameters, and their discrete event sequences (PLC states, I/O signal edges), continuous signals (*e.g.,* axis positions), and key performance indicators (*e.g.,* cycle time) are compared. A scenario counts as equivalent if the event sequences match, events are shifted by at most a timing tolerance $\delta$, and signals and key performance indicators deviate by at most tolerances $\varepsilon$ that the VC engineer can adjust. Intended behavioral changes are declared by the engineer in a change specification: deviations covered by it are classified as intended, all others as unintended divergences that trigger the CIA.

To facilitate developer understanding of these isolated discrepancies, the methodology incorporates an explainability component that leverages LLMs and small language models to articulate the structural differences between V1 and V2.

## *B. Change Impact Analysis Across a VCSM*

To proactively understand the impact of proposed modifications and facilitate the repair of AML VCSMs, our methodology establishes a generic and extensible framework for consistency checking across DSMs. This framework comprehensively addresses both intra-model consistency, such as identifying redundancies, ambiguities, and syntactic or semantic gaps introduced by element modifications, and inter-model consistency, ensuring that cross-model references remain valid when referenced elements are altered or deleted. To effectively pinpoint the specific modifications responsible for behavioral discrepancies or inconsistencies between two versions of a VCSM (V1 and V2), our methodology employs a delta-based CIA approach. While prior phases, such as differential fuzzing, successfully highlight behavioral deviations, they do not isolate the causative structural modifications. Therefore, within the scope of our method, we adapt delta-based techniques [55], [56] to automatically generate a sequence of atomic changes, specifically insertions and deletions, referred to as deltas, that cover the transition from V1 to V2. Utilizing the previously established multi-level KG representation, we compute these deltas and express them using the concrete syntax of AML. An atomic delta inserts or deletes a single KG edge or attribute value. Elements are matched across versions via their CAEX IDs, with hierarchical path, name, and role class as fallback. Deltas on the same element are combined into updates, and a relocated subgraph becomes a single move delta with its internal changes attached. This keeps the delta tree small and root causes at the level of engineering changes.

To resolve the dependencies among these changes (*i.e.,* identifying which problematic deltas require the prior application of others), we conduct an effect chain analysis [57] across the KGs and the resulting delta chains. This analysis yields a hierarchical delta tree, where each node encapsulates a single delta, and distinct paths to the leaf nodes describe alternative sequences for reconstructing the modified VCSM V2. For the core impact analysis, we systematically traverse this tree and test partial sequences starting from the root by synthesizing intermediate models (V3). If the application of a specific delta chain induces an unintended semantic or behavioral shift in the synthesized model, those specific deltas are isolated as the root cause of the destructive break.

## *C. Model Repair via Deterministic CP*

The proposed method repairs inconsistencies in heterogeneous VCSMs represented in AML. The approach is based on a catalog of AML-specific repair rules derived from the IEC 62714 specification, established industry best practices [58], expert interviews, and transferable concepts from UML-based model repair [59]. These rules address common defects such as ambiguous naming in identical scopes, broken references, and misaligned type-instance relations, and are formalized as model-to-model transformations. To manage overlapping rule patterns and to keep the catalog maintainable, we introduce a transformation reuse concept featuring transformation inheritance. To address inconsistencies that cannot be resolved fully automatically, the framework incorporates interactive repair mechanisms and dedicated representations of model differences and repair suggestions [60] to support comprehensibility for VC experts.

## *D. Model Repair via Non-Deterministic CP*

Rule catalogs cannot anticipate all inconsistencies, in particular semantic ones that span several DSMs or whose resolution depends on the design intent, such as deciding which of two conflicting parameter values is correct. For these cases, we complement deterministic CP with AI-based repair. Given the root-cause deltas from CIA, the affected KG subgraph, and the violated consistency rules, an LLM-based repair agent with tool access, similar to RepairAgent [38], generates several candidate repairs as sequences of KG edit operations, which are translated back to AML. Since these candidates are non-deterministic and possibly incorrect, none is applied directly. Instead, each candidate is validated against the same executable oracles as before: it must pass the consistency checks of Sec. III-B, and the repaired model must not introduce unintended divergences according to the criteria of Sec. III-A. Behavioral differences between candidates serve as positive and negative examples that steer further generation [39]. This mitigates the problem that the desired repaired model is unknown beforehand [40]: instead of specifying the target model, candidates are filtered by executable criteria. Valid candidates are ranked, *e.g.,* by edit size and number of affected DSMs, and presented to the VC engineer for approval in the interactive repair layer. Accepted repairs can be generalized into new rules for the deterministic catalog of Sec. III-C.

Crucially, both repair mechanisms are integrated into a unified, holistic workflow for CIA and CP. This end-to-end workflow ingests two AML VCSMs, constructs their multi-level KG representations, executes consistency checking, analyzes change impacts via differential fuzzing, and applies deterministic and validated non-deterministic repairs to automatically or semi-automatically resolve destructive breaks.

## *E. Incrementally Deriving DTs from AML VCSMs*

To streamline the derivation of DTs from VCSMs and reduce the manual modeling effort typically required, our methodology adapts established techniques for generating standard-compliant DT software architectures (*cf.* Sec. II-B). By mapping the VCSM KG representation to the requisite DT software models, we develop targeted model-to-code transformations that automate large portions of the DT generation process. Because the DT architecture involves complex, $n$-to-$m$ relations between input models and generated software components, we compute a dedicated KG to track these specific model-code dependencies. To enable efficient, incremental generation rather than costly full-system rebuilds, we modularize the DT architecture. By reusing the delta tree generation methodologies, the framework detects precise modifications within the VCSM and regenerates only the strictly affected architectural components, *i.e.,* those with a trace link in the model-code KG to at least one changed VCSM element, integrating them via established structural patterns [61].

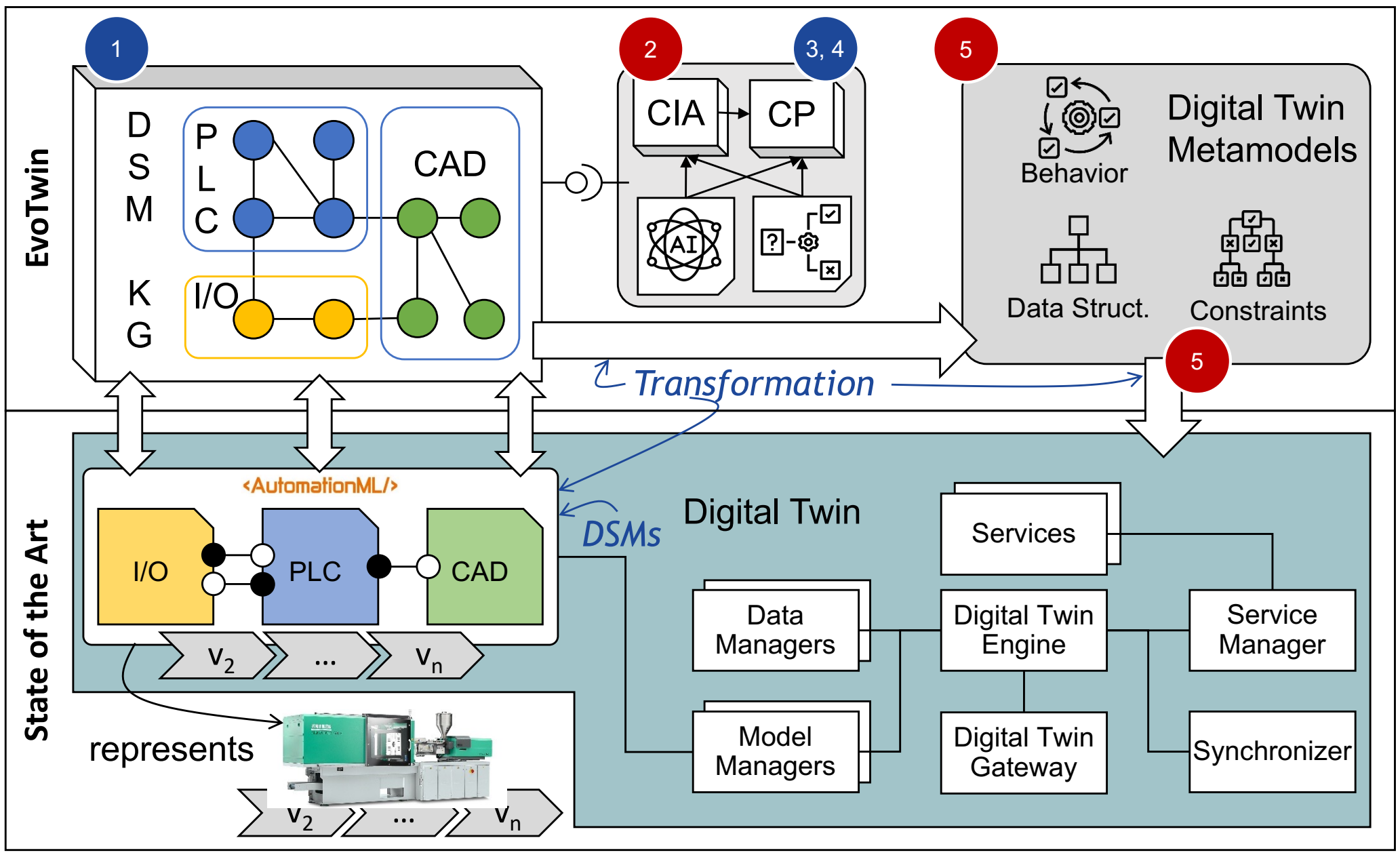

Fig. 1. Method for automated VCSM and DT co-evolution.

### *F. Running Example*

We illustrate the method with the injection molding machine of a lab-scale demonstrator (*cf.* Fig. 1). For a new variant of an automotive interior part, a new mold is installed together with a mold protection sensor `B12` that detects whether a molded part remains in the mold area. The PLC interlock is adapted so that the clamping unit only closes if no part remains in the mold. From V1 to V2, this affects the CAD/kinematics model (mold geometry and sensor mounting), the I/O model (new digital input `DI_1.3`), and the PLC model (additional interlock condition). The engineer declares the intended behavior, *i.e.,* that the clamping unit must not close while a part remains in the mold, in the change specification. The method then proceeds as follows: (i) *Technical consistency.* In the KG of V2, `B12` becomes an instance node identified by its CAEX ID, typed by its role class, and linked via an `InternalLink` to `DI_1.3`. Inter-model consistency checking reveals that `DI_1.3` is not mapped to any variable in the PLCopen XML model, so the new interlock refers to an undeclared variable and V2 cannot be compiled. Behavioral comparison is therefore not yet possible, and the inserted link without a corresponding PLC variable is reported as the cause. (ii) *Repair.* The deterministic rule *complete dangling signal reference* adds the missing variable declaration and maps it to `DI_1.3`. The repaired V2 passes the consistency checks and compiles. (iii) *Behavioral comparison.* Differential fuzzing stimulates V1 and the repaired V2 with varying ejection results and cycle timings. The deviation that the clamping unit no longer closes while a part remains in the mold is covered by the change specification and classified as intended. A further deviation, such as a cycle time increase beyond the tolerance due to the additional check, would not be covered and would be reported as an unintended divergence. (iv) *DT update.* In the model-code KG, `DI_1.3` is linked to a data point of the machine's data manager and to the synchronizer mapping that connects the DT to the PLC signal. As only these components have trace links to changed elements, only they are regenerated.

## IV. EXPECTED BENEFITS AND EVALUATION PLAN

The proposed methodology yields three primary benefits for the lifecycle management of complex CPPSs: (1) Reliability: Eliminating engineering decisions based on stale data or inconsistent models. (2) Efficiency: Removing the manual software engineering bottleneck in DT maintenance. (3) Scalability: Enabling DTs to smoothly evolve and scale alongside the physical system over decades. To evaluate these benefits, we will conduct a comprehensive empirical evaluation structured around a controlled laboratory experiment and an industrial case study. This dual-phase approach will assess the framework's accuracy, performance, and practical applicability.

**Lab-Scale Demonstrator:** The initial evaluation will be conducted on a physical, lab-scale CPPS demonstrator at our institute with an existing, well-documented model corpus. This controlled environment will allow us to systematically inject predefined structural and semantic changes into the AML VCSMs, such as the variant-driven change of the running example (*cf.* Sec. III-F). Each injected change will be labeled as an intended behavioral change, an unintended divergence, or a technical consistency issue, so that results can be reported separately for each category. Along Req-1 to Req-3, we plan to measure:

- **Analysis Accuracy:** The precision and recall of the CIA in successfully isolating root structural modifications and behavioral discrepancies via differential fuzzing.
- **Repair Effectiveness:** The success rate of the automated CP system, specifically quantifying the percentage of destructive breaks resolved by formalized model transformations without manual intervention.
- **Incremental Efficiency:** A quantitative benchmarking of the computational resources and time required to execute the incremental DT synthesis, directly compared against traditional, monolithic system rebuilds.

**Industrial Case Study and Expert Assessment:** Following laboratory validation, the framework will be deployed in an industrial case study involving highly complex, real-world VCSMs. This phase will test the scalability of the multi-level KG representations and the robustness of the consistency preservation framework under true industrial loads. Because fully automated repair is not always feasible for highly ambiguous semantic breaks, this phase will also prioritize a qualitative evaluation of the framework's interactive repair layer. Through semi-structured interviews and usability testing with VC experts, we will assess the comprehensibility of the system's generated repair suggestions and the overall effectiveness of its visual discrepancy reporting.

## V. Conclusion

The increasing complexity and lifecycle longevity of CPPSs demand robust mechanisms to manage the evolution of their underlying simulation models. This paper presented an end-to-end framework for CP and CIA of AML-based VCSMs. Future empirical validation across laboratory demonstrators and industrial case studies will quantify the framework's efficiency, ensuring that DTs can reliably and scalably evolve alongside their physical counterparts.

## References

[1] W. Kritzinger, M. Karner, G. Traar, J. Henjes, and W. Sihn, “Digital Twin in manufacturing: A categorical literature review and classification,” *IFAC-PapersOnLine*, 2018.

[2] F. Tao, H. Zhang, A. Liu, and A. Y. C. Nee, “Digital twin in industry: State-of-the-art,” *IEEE Transactions on Industrial Informatics*, 2019.

[3] M. Dalibor, N. Jansen, B. Rumpe, D. Schmalzing, L. Wachtmeister, M. Wimmer, and A. Wortmann, “A cross-domain systematic mapping study on software engineering for Digital Twins,” *Journal of Systems and Software*, 2022.

[4] Digital Twin Consortium, “Platform Stack Architectural Framework: An Introductory Guide.” online, 2023. Accessed: 2025-12-02.

[5] S. A. Sierla, M. Azangoo, K. Rainio, N. Papakonstantinou, A. Fay, P. Honkamaa, and V. Vyatkin, “Roadmap to semi-automatic generation of digital twins for brownfield process plants,” *J. Ind. Inf. Integr.*, 2022.

[6] I. Alfonso, J.-S. Sottet, P. Brimont, and J. Cabot, “Modeling the obsolescence of models,” *SoSyM*, 2025.

[7] VDI/VDE-Gesellschaft Mess- und Automatisierungstechnik, “VDI/VDE 3693 Blatt 1: Virtuelle Inbetriebnahme – Modellarten und Begriffe (Virtual commissioning – Model types, terms, and definitions).” VDI/VDE Guideline, Berlin: DIN Media, May 2025.

[8] T. Lechler, E. Fischer, M. Metzner, A. Mayr, and J. Franke, “Virtual commissioning – scientific review and exploratory use cases in advanced production systems,” *Procedia CIRP*, 2019.

[9] M. Fedai, U. Epple, R. Drath, and A. Fay, “A metamodel for generic data exchange between various CAE systems,” in *MATHMOD*, Vienna, 2003.

[10] J. Zhao, M. Schamp, S. Hoedt, E.-H. Aghezzaf, and J. Cottyn, “AutomationML in Industry 4.0 environment: A systematic literature review,” *SCAP*, 2021.

[11] K. Güttel and A. Fay, “Beschreibung von fertigungstechnischen Anlagen mittels CAEX,” *atp edition*, 2008.

[12] R. Arnaud and M. C. Barnes, *COLLADA: Sailing the gulf of 3D digital content creation*. CRC Press, 2006.

[13] L. Hundt, A. Lüder, R. Drath, and B. Grimm, “Verhaltensbeschreibung mit PLCopen XML,” in *Datenaustausch in der Anlagenplanung mit AutomationML: Integration von CAEX, PLCopen XML und COLLADA*, Springer, 2009.

[14] P. Hoffmann, R. Schumann, T. M. A. Maksoud, and G. C. Premier, “Virtual commissioning of manufacturing systems: A review and new approaches for simplification,” in *ECMS*, 2010.

[15] M. S. Gill, J. Zhang, A. Wortmann, and A. Fay, “Toward automating the composition of digital twins within system-of-systems,” in *ETFA*, IEEE, 2024.

[16] K. Hölldobler, B. Rumpe, and A. Wortmann, “Software language engineering in the large: towards composing and deriving languages,” *Computer Languages, Systems & Structures*, 2018.

[17] M. V. Cengarle, H. Grönniger, and B. Rumpe, “Variability within modeling language definitions,” in *MODELS*, Springer, 2009.

[18] N. Kahani, M. Bagherzadeh, J. R. Cordy, J. Dingel, and D. Varró, “Survey and classification of model transformation tools,” *SoSyM*, 2019.

[19] K. Hölldobler, B. Rumpe, and I. Weisemöller, “Systematically deriving domain-specific transformation languages,” in *MODELS*, IEEE, 2015.

[20] L. C. Briand, Y. Labiche, L. O'Sullivan, and M. M. Sówka, “Automated impact analysis of UML models,” *Journal of Systems and Software*, 2006.

[21] D. Kchaou, N. Bouassida, and H. Ben-Abdallah, “UML models change impact analysis using a text similarity technique,” *IET Software*, 2017.

[22] Y. Vanommeslaeghe, B. V. Acker, M. Cornelis, and P. D. Meulenaere, “Towards continuous verification and validation of multi-domain system designs,” in *ACM/IEEE International Conference on Model Driven Engineering Languages and Systems, MODELS 2023 Companion, Västerås, Sweden, October 1-6, 2023*, IEEE, 2023.

[23] A. Colantoni, B. Horváth, Á. Horváth, L. Berardinelli, and M. Wimmer, “Towards continuous consistency checking of DevOps artefacts,” in *MODELS*, IEEE, 2021.

[24] A. Lauer, J. Kosiol, and G. Taentzer, “Empowering model repair: A rule-based approach to graph repair without side effects,” in *MODELS*, IEEE, 2023.

[25] C. Boudjemila, F. Dagnat, and S. M. Perez, “Towards evolving secured multi-model systems with model federation,” in *MODELS*, IEEE, 2023.

[26] A. Fan, B. Gokkaya, M. Harman, M. Lyubarskiy, S. Sengupta, S. Yoo, and J. M. Zhang, “Large language models for software engineering: Survey and open problems,” in *ICSE-FoSE*, IEEE, 2023.

[27] B. Sultan and L. Apvrille, “AI-driven consistency of SysML diagrams,” in *MODELS* (A. Egyed, M. Wimmer, M. Chechik, and B. Combemale, eds.), ACM, 2024.

[28] A. Rahimi, M. Tisi, S. K. Rahimi, and L. Berardinelli, “Towards generating structurally realistic models by generative adversarial networks,” in *MODELS*, IEEE, 2023.

[29] A. Lüder, K. Meixner, A. Behnert, and S. Biffl, “Modelling engineered object dependencies in an AutomationML-based tool chain,” in *ETFA*, IEEE, 2021.

[30] S. Ananieva, E. Burger, and C. Stier, “Model-driven consistency preservation in AutomationML,” in *CASE*, IEEE, 2018.

[31] A. Lüder, J. Pauly, and M. Wimmer, “Modelling consistency rules within production system engineering,” in *CASE*, IEEE, 2018.

[32] R. Jongeling, F. Ciccozzi, J. Carlson, and A. Cicchetti, “Consistency management in industrial continuous model-based development settings: a reality check,” *SoSyM*, 2022.

[33] M. Barkowsky and H. Giese, “Incremental model transformations with triple graph grammars for multi-version models and multi-version pattern matching,” *SoSyM*, 2025.

[34] P. Stevens, “Maintaining consistency in networks of models: bidirectional transformations in the large,” *SoSyM*, 2020.

[35] S. Popoola, J. Gray, A. García-Domínguez, and D. S. Kolovos, “Analyzing model changes with Loupe,” in *MODELS* (T. Kühn and V. Sousa, eds.), ACM, 2022.

[36] T. Saglam and T. Kühn, “Towards the co-evolution of models and artefacts of industrial tools through external views,” in *MODELS*, IEEE, 2021.

[37] R. Kretschmer, D. E. Khelladi, R. E. Lopez-Herrejon, and A. Egyed, “Consistent change propagation within models,” *SoSyM*, 2021.

[38] I. Bouzenia, P. Devanbu, and M. Pradel, “RepairAgent: An autonomous, LLM-based agent for program repair,” in *ICSE*, IEEE, 2025.

[39] J. Kong, X. Xie, M. Cheng, S. Liu, X. Du, and Q. Guo, “ContrastRepair: Enhancing conversation-based automated program repair via contrastive test case pairs,” *TOSEM*, 2025.

[40] A. Barriga, A. Rutle, and R. Heldal, “AI-powered model repair: An experience report—lessons learned, challenges, and opportunities,” *SoSyM*, 2022.

[41] J. Michael, L. Cleophas, S. Zschaler, T. Clark, B. Combemale, T. Godfrey, D. E. Khelladi, V. Kulkarni, D. Lehner, B. Rumpe, *et al.*, “Model-driven engineering for digital twins: Opportunities and challenges,” *Systems Engineering*, 2025.

[42] M. Heithoff, J. Michael, B. Rumpe, J. Pfeiffer, A. Wortmann, and J. Zhang, “A method for model-driven engineering of digital twins in manufacturing,” in *MODELS*, 2025.

[43] J. Pfeiffer, J. Zhang, B. Combemale, J. Michael, B. Rumpe, M. Wimmer, and A. Wortmann, “Towards a unifying reference model for digital twins of cyber-physical systems,” in *ETFA*, IEEE, 2025.

[44] D. Lehner, S. Sint, M. Vierhauser, W. Narzt, and M. Wimmer, “AML4DT: A model-driven framework for developing and maintaining digital twins with AutomationML,” in *ETFA*, IEEE, 2021.

[45] F. Delussu, D. Manzione, R. Meo, G. Ottino, and M. Asare, “Experiments and comparison of digital twinning of photovoltaic panels by machine learning models and a cyber-physical model in Modelica,” *TII*, 2022.

[46] D. Lehner, J. Zhang, J. Pfeiffer, S. Sint, A.-K. Splettstößer, M. Wimmer, and A. Wortmann, “Model-driven engineering for digital twins: a systematic mapping study,” *SoSyM*, 2025.

[47] P. P. Schmidt and A. Fay, “Potential of dynamically adaptable simulation models for virtual commissioning,” *Simul. Notes Eur.*, 2015.

[48] F. Ferle, S. Chen, A. M. Kuhn, L. Klingel, C.-C. Schenke, W. Tekouo, A. Verl, and S. Ihlenfeldt, “Continued use of virtual commissioning models: A novel approach toward digital twins for automated production systems,” *The International Journal of Advanced Manufacturing Technology*, 2026.

[49] J. Hur, S. Song, D. Kwon, E. Baek, J. Kim, and B. Lee, “DifuzzRTL: Differential fuzz testing to find CPU bugs,” in *S&P*, IEEE, 2021.

[50] Y. Noller, “Differential program analysis with fuzzing and symbolic execution,” in *ASE*, 2018.

[51] H. Liang, X. Pei, X. Jia, W. Shen, and J. Zhang, “Fuzzing: State of the art,” *IEEE Transactions on Reliability*, 2018.

[52] J. Li, B. Zhao, and C. Zhang, “Fuzzing: a survey,” *Cybersecurity*, 2018.

[53] J. Guo, Y. Jiang, Y. Zhao, Q. Chen, and J. Sun, “DLFuzz: Differential fuzzing testing of deep learning systems,” in *ESEC/FSE*, 2018.

[54] L. Bernhard, T. Scharnowski, M. Schloegel, T. Blazytko, and T. Holz, “JIT-picking: Differential fuzzing of JavaScript engines,” in *CCS*, 2022.

[55] D. Zeginis, Y. Tzitzikas, and V. Christophides, “On the foundations of computing deltas between RDF models,” in *ISWC*, Springer, 2007.

[56] T. Berners-Lee and D. Connolly, “Delta: An ontology for the distribution of differences between RDF graphs.” W3C Design Issues, https://www.w3.org/DesignIssues/Diff, 2004.

[57] L. C. Briand, Y. Labiche, and L. O’Sullivan, “Impact analysis and change management of UML models,” in *ICSM*, IEEE, 2003.

[58] R. Drath, *AutomationML: The Industrial Cookbook*. Walter de Gruyter GmbH & Co KG, 2021.

[59] H. Klare, “Multi-model consistency preservation,” in *MODELS*, 2018.

[60] R. Jolak, M. Savary-Leblanc, M. Dalibor, A. Wortmann, R. Hebig, J. Vincur, I. Polasek, X. Le Pallec, S. Gérard, and M. R. Chaudron, “Software engineering whispers: The effect of textual vs. graphical software design descriptions on software design communication,” *Empirical Software Engineering*, 2020.

[61] T. Greifenberg, K. Hölldobler, C. Kolassa, M. Look, P. M. S. Nazari, K. Müller, A. N. Pérez, D. Plotnikov, D. Reiss, A. Roth, B. Rumpe, M. Schindler, and A. Wortmann, “A comparison of mechanisms for integrating handwritten and generated code for object-oriented programming languages,” in *MODELSWARD* (S. Hammoudi, L. F. Pires, P. Desfray, and J. Filipe, eds.), SciTePress, 2015.